\documentclass[twocolumn,nofootinbib,english,aps,prd,reprint,floatfix,notitlepage,preprintnumbers,superscriptaddress,longbibliography]{revtex4-1}
\pdfoutput=1
\usepackage{lmodern}

\usepackage{bm}
\usepackage[T1]{fontenc}
\usepackage[latin9]{inputenc}
\usepackage{geometry}
\usepackage{subfigure,lmodern, amsmath,amssymb, graphicx, pifont, adjustbox, bm, xcolor}
\usepackage{amsfonts}
\usepackage{enumitem}
\usepackage{comment}
\usepackage{mathtools}
\usepackage{float}
\usepackage{slashed}
\usepackage{ragged2e}
\usepackage{array}
\DeclareUnicodeCharacter{03B1}{\ensuremath{\alpha}}
\usepackage{amsfonts}
\usepackage[dvipsnames]{xcolor}
\definecolor{darkgreen}{rgb}{0,0.5,0}
\definecolor{darkblue}{rgb}{0,0,0.6}
\definecolor{purple}{rgb}{0.4,.2,0.7}
\usepackage{graphicx}
\graphicspath{{figures/}}
\newcommand{\be}{\begin{equation}}
\newcommand{\ee}{\end{equation}}
\newcommand{\bea}{\begin{eqnarray}}
\newcommand{\eea}{\end{eqnarray}}

\usepackage{stackengine}
\usepackage{esint}
\usepackage[unicode=true,pdfusetitle,
 bookmarks=true,bookmarksnumbered=false,bookmarksopen=false,
 breaklinks=false,pdfborder={0 0 1},backref=false,colorlinks=true]
 {hyperref}
\hypersetup{
 pdfauthor={Aidan Herderschee, Grant N. Remmen},
 citecolor=black,linkcolor=black,urlcolor=black}

\newcommand{\appendixref}[1]{\hyperref[#1]{appendix~\ref{#1}}}
\def\equationautorefname~#1\null{eq.\,(#1)\null}
\usepackage{breakurl}
\usepackage{breakurl}
\usepackage[hang,flushmargin]{footmisc} 
\allowdisplaybreaks
\makeatletter
\usepackage{etoolbox}
\robustify{\int}

\makeatletter
\DeclareRobustCommand{\magQ}{\mathpalette\magQ@{}}
\newcommand*{\magQ@}[2]{%
  \begingroup
    \setbox\z@=\hbox{$\m@th#1Q$}%
    \setbox\tw@=\hbox{$\m@th#1\widetilde{\phantom{Q}}$}%
    \dimen@=\dimexpr\ht\tw@-1.42\ht\z@\relax
    \rlap{\lower\dimen@\box\tw@}Q%
  \endgroup}
\makeatother

\apptocmd{\thebibliography}{%
  \justifying
  \setlength{\leftskip}{7.4mm}%
  \everydisplay\expandafter{%
    \the\everydisplay
    \displayindent=\leftskip
    \displaywidth=\dimexpr
      \columnwidth-\leftskip-\rightskip\relax
  }%
}{}{}

\usepackage{relsize}
\usepackage{babel}

\makeatletter
\def\simgt{\mathrel{\lower2.5pt\vbox{\lineskip=0pt\baselineskip=0pt
           \hbox{$>$}\hbox{$\sim$}}}}
\def\simlt{\mathrel{\lower2.5pt\vbox{\lineskip=0pt\baselineskip=0pt
           \hbox{$<$}\hbox{$\sim$}}}}
\makeatother

\usepackage{changepage}

\newcommand{\AH}[1]{\textbf{\color{red} #1}}

\newcommand{\TBD}[1]{\AH{[TBD]}}

\newif\ifshowchanges
\showchangestrue
\newrobustcmd{\chg}[1]{\ifshowchanges\ {\color{red}[#1]}\fi}

\allowdisplaybreaks[1]

\begin{document}
\raggedbottom
\preprint{MIT-CTP/6166}
\title{The Magnetic Weak Gravity Conjecture from the Gravitational Path Integral}
\author{Aidan Herderschee}
\affiliation{Center for Theoretical Physics -- a Leinweber Institute, Massachusetts Institute of Technology, Cambridge, MA 02139, USA}
\author{Grant N.~Remmen}
\affiliation{Center for the Fundamental Laws of Nature, \\ 
Harvard University, Cambridge, MA 02138, USA} 

\begin{abstract}\noindent
We derive the magnetic Weak Gravity Conjecture (WGC) in four-dimensional Einstein--Maxwell theory from a positivity constraint on the finite-region gravitational path integral (GPI). This constraint follows if the GPI computes ensemble moments of positive semidefinite observables, such as state norms. Alternatively, the same constraint follows from requiring a particular state prepared by the GPI to have positive norm. At weak coupling, we construct boundary conditions for which pure Einstein--Maxwell theory violates this constraint by an exponentially large factor. We show that avoiding this violation requires Einstein--Maxwell theory to break down at a scale of order $e M_{\rm Pl}$ or below. Magnetic monopoles restore positivity only if they obey the magnetic WGC with unit charge.
\end{abstract}
\maketitle

\section{Introduction}
The Weak Gravity Conjecture (WGC) proposes a quantitative connection between consistency of quantum gravity and the parameters of low-energy effective theory~\cite{Arkani-Hamed:2006emk}: any abelian gauge theory coupled to gravity must possess a state with superextremal charge-to-mass ratio larger than that of an extremal black hole.
Among the most celebrated conjectures of the Swampland program~\cite{Vafa:2005ui,Susskind:1995da,Arkani-Hamed:2006emk,Banks:1988yz,Polchinski:2003bq,Banks:2010zn,Harlow:2018tng,Harlow:2022ich}, the WGC touches on the evaporation of black holes~\cite{Susskind:1995da,Arkani-Hamed:2006emk}, the absence of global symmetries~\cite{Banks:2010zn,Harlow:2018tng}, and naturalness in quantum field theory~\cite{Cheung:2014vva}. The magnetic form of the WGC requires the associated abelian gauge theory, and perhaps local field theory itself, to break down at a low scale $\Lambda \lesssim e M_{\rm Pl}$~\cite{Arkani-Hamed:2006emk}, where $e$ is the gauge coupling and $M_{\rm Pl}$ is the Planck mass.
In the form we derive, there are two possibilities. Either new physics appears below this scale, or there is a horizonless magnetic soliton, i.e., a magnetic monopole, lighter than the extremal black hole of unit magnetic charge. Such a monopole is superextremal, and the gauge theory breaks down in its core.
In this work, we give a bottom-up derivation of this form of the magnetic WGC from the gravitational path integral (GPI).

Our starting point is the GPI with the finite-wall boundary conditions of Refs.~\cite{Liu:2024ymn,Bousso:2026btw,Bousso:2026txw}, which computes observables associated with finite spacetime regions. The full gravitational partition function by definition sums over topologies~\cite{Hawking:1978pog,Coleman:1988cy,Saad:2019lba,Marolf:2020xie,Giddings:1988cx} consistent with these boundary conditions.
More concretely, our choice of boundary conditions, which corresponds to the choice of operator our GPI is computing, picks out only manifolds $M$---hereafter called the {\it cavity}---for which the boundary $\partial M$ is a closed three-manifold of our choosing, hereafter called the {\it wall} $W$, which defines our observable $Z[W]$. For simplicity, throughout this paper, we adopt a minisuperspace approach in which we assume our GPI is dominated by spherically symmetric solutions. In \ref{appendix}, we replace spherical symmetry by stationarity, keeping axial symmetry.\footnote{A metric is stationary if a Killing vector generates translations in Euclidean time. It is static if this Killing vector is also hypersurface orthogonal~\cite{Carroll:1997ar}. We lack the computational control to search systematically through solutions that are neither spherically symmetric nor stationary.}

Our central assumption is that this finite-region GPI computes moments in an ensemble average over theories~\cite{Giddings:1988cx,Marolf:2020xie,DiUbaldo:2026tkx}, each of which has a positive semidefinite inner product.\footnote{Recent work argues that the spectrum can be extracted directly from
the gravitational path integral by evaluating partition functions with generic sources~\cite{McNamara:2026isz}. The argument assumes that the path integral factorizes on disconnected boundaries, as it does in a fixed $\alpha$-sector in Coleman's terminology~\cite{Coleman:1988cy}. Our derivation of the WGC concerns the ensemble-averaged path integral, in which connected wormholes obstruct factorization.} 
This perspective was initially motivated in generic spacetime dimensions by Coleman~\cite{Coleman:1988cy} and later realized concretely by Jackiw--Teitelboim (JT) gravity in $\mathrm{AdS}_2$~\cite{Saad:2019lba,Stanford:2019vob,Marolf:2020xie}.\footnote{See Ref.~\cite{Harlow:2026hky} for an alternative perspective.} Ensemble positivity constrains moments of nonnegative observables, such as the unnormalized norm of a state defined on each member of the ensemble. Consider such an observable $Z$ with the moments
\begin{equation}
	\overline{Z^n}=\int_0^{\infty} dZ\, Z^n p(Z) , \qquad p(Z)\ge 0 ,
	\label{eq:moments}
\end{equation}
where the bar denotes the ensemble average and $p(Z)$ is the probability density of $Z$. When we compute the $n$th moment $\overline{Z[W]^n}$, the GPI sums over ${\rm U}(1)$ gauge fields, metrics, and topologies for (compact, smooth, orientable, real, Euclidean\footnote{While the requirements of compactness and orientability can in principle be weakened, the concrete example of two-dimensional JT gravity explicitly includes only orientable and compact manifolds, motivating this assumption~\cite{Saad:2019lba}.}) four-dimensional manifolds $M$ for which $\partial M$ comprises $n$ disjoint copies of $W$.
Positivity of $p(Z)$ then implies
\begin{equation}
	\overline{Z} \ge 0 , \quad \overline{Z^2} - (\overline{Z})^{2} \ge 0 , \quad \overline{Z}\,\overline{Z^3} - (\overline{Z^2})^{2} \ge 0 .
	\label{eq:x-positivity}
\end{equation}
Alternatively, if we are allowed to prepare states containing disconnected closed components, Eq.~(\ref{eq:x-positivity}) follows simply from positivity of the gravitational inner product, a weaker assumption than ensemble positivity~\cite{DiUbaldo:2026tkx}.
While these inequalities are automatically satisfied in pure JT gravity, they can constrain the low-energy interactions between gravity and matter~\cite{DiUbaldo:2026rly}.

In this paper, we argue that the magnetic WGC is one such constraint. We find that there is a choice of boundary conditions in pure Einstein--Maxwell theory that defines a state norm, and is thereby nonnegative, but violates Eq.~(\ref{eq:x-positivity}). Specifically, we impose boundary conditions on a cavity whose size is set by a single unit of magnetic charge, which at weak electric coupling is macroscopically large. This violation can be avoided in two ways. First, Einstein--Maxwell theory may already fail at the scale of the cavity. Second, adding magnetic solitons invalidates the pure Einstein--Maxwell calculation. As we will show, these solitons must not be charged black holes, but rather they must be horizonless, i.e., magnetic monopoles, and of unit charge. To alleviate positivity violation, such a monopole must fit inside the cavity and is therefore superextremal, providing the state mandated by the WGC.\footnote{We briefly discuss supersymmetric theories, which allow extremal magnetic monopoles, in Sec.~\ref{sec:magmono}.}
As emphasized in Ref.~\cite{Arkani-Hamed:2006emk}, the field energy of a magnetic charge outside a core of radius $r_{\rm c}$ scales as $1/e^2 r_{\rm c}$, so a soliton avoids collapse into a black hole only if $r_{\rm c} \gtrsim 1/e M_{\rm Pl}$. New physics must therefore appear in the core. In either case, pure Einstein--Maxwell theory breaks at some energy $\Lambda \lesssim e M_{\rm Pl}$ below the Planck scale. 

\section{Setup}
 
We consider Einstein--Maxwell theory with a ${\rm U}(1)$ gauge field $A$ at weak electric coupling in four spacetime dimensions. 
The Euclidean action for the cavity $M$ with wall $\partial M$ is
\begin{equation}
\hspace{-1mm}
I= -\frac{1}{16\pi G}\int_M d^4x\sqrt{g}\,R\,+\,\frac{1}{4e^2}\int_M d^4x\sqrt{g} \,F_{\mu\nu}F^{\mu\nu} ,\hspace{-1mm}
\label{eq:action}
\end{equation}
for Ricci scalar $R$ and field strength $F={\rm d}A$. 
The electric charge $Q$ and the magnetic charge $\widetilde Q$ are fluxes through a two-sphere, 
\begin{equation}
Q=-\frac{i}{e^2}\int_{S^2}\star F\in \mathbb{Z},\qquad
\widetilde Q=\frac{1}{2\pi}\int_{S^2}F\in \mathbb{Z},
\label{eq:charge}
\end{equation}
where the star denotes the Hodge dual.\footnote{We use uppercase letters for fluxes and black hole charges, and lowercase letters for particle and soliton charges.}
The factor of $i$ appears because the electric field of a real charge is imaginary in Euclidean signature. Both charges are integers in our normalization.
An extremal electric Reissner--Nordstr\"om black hole has mass $M_{\rm BH}=M_{\rm Pl} e|Q|/\sqrt{4\pi}$, writing $M_{\rm Pl} = 1/\sqrt{G}$.

According to Refs.~\cite{Bousso:2026btw,Bousso:2026txw}, the GPI computes unnormalized inner products of states in the gravitational Hilbert space, $Z=\langle\Psi_1|\Psi_2\rangle$, where by choosing our observable we in effect prepare an insertion between the bra and ket to compute an expectation value. As discussed in the introduction, assuming that the GPI computes ensemble averages as in Eq.~(\ref{eq:moments}), in terms of the action $I$ we explicitly have
\begin{equation}
\begin{aligned}
\kappa_n&=\sum_{\substack{\partial M=\sqcup^{n}W\\ M\ {\rm connected}}}\int\mathcal{D}g\,\mathcal{D}A\;e^{-I[g,A]},
\end{aligned}
\label{eq:moments-gpi}
\end{equation} 
where the connected contributions compute the cumulants $\kappa_n$~\cite{Saad:2019lba,Marolf:2020xie,DiUbaldo:2026rly}, defined via $\log\overline{e^{tZ}}=\sum_n \kappa_n t^n/n!$. In particular, $\kappa_1 = \overline{Z}$, $\kappa_2 = \overline{Z^2}-\overline{Z}^2$, $\kappa_3 = \overline{Z^3} - 3\overline{Z^2}\ \overline{Z} + 2\overline{Z}^3$, and so on.
Note that, in $\kappa_n$, the GPI sums over cavities whose boundary comprises $n$ disjoint copies of $W$.

When $Z$ is nonnegative, as for a norm per reflection positivity, ensemble positivity constrains the first three cumulants. Concretely, the third inequality in Eq.~(\ref{eq:x-positivity}) becomes
\begin{equation}
\kappa_1\kappa_3+\kappa_1^2\kappa_2-\kappa_2^2\ge0 .
\label{eq:positivity}
\end{equation}
Following Ref.~\cite{DiUbaldo:2026rly}, we take the $\kappa_3$ term---defined by three-wall cavities---to be sufficiently suppressed as to be safely ignored for the boundary conditions we will use.

\section{Boundary Conditions}

\begin{figure}[t]
\centering
\includegraphics[width=0.9\columnwidth]{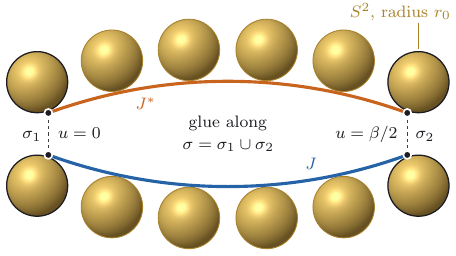}
\caption{Exploded view of the wall $W$. The ket face $J$ (blue line) and the bra face $J^*$ (orange line) are each an interval in $u$ with a two-sphere over every point. The gold spheres show a few of these two-spheres. Each sphere touches the line at its own point. Each face ends on the joints $\sigma_1$ and $\sigma_2$. They are the two-spheres of radius $r_0$ (black rims) over the end points of the lines (black dots). Gluing $J^*$ to $J$ along the joints (dashed lines) recovers $W$. The GPI on $W$ then computes the norm of the state prepared on the joints.
}
\label{fig:gluing}
\end{figure}

We now construct the operator that we will use to derive the magnetic WGC. We take it to be the unnormalized density operator $\tilde\rho=|\Psi\rangle\langle\Psi|$ of a state $|\Psi\rangle$ prepared by elliptic boundary conditions~\cite{Bousso:2026btw,Bousso:2026txw,Liu:2024ymn}, so that its trace $\operatorname{Tr}\tilde\rho=\langle\Psi|\Psi\rangle$ is computed by the GPI with closed boundary conditions on the wall $W$. We choose $W$ to have topology $S^1\times S^2$, with the circle parameterized by a dimensionless conformal coordinate $u\sim u+\beta$. The two-spheres at the antipodal points $u=0$ and $u=\beta/2$ define the {\it joints} $\sigma_1$ and $\sigma_2$, and we write $\sigma=\sigma_1\cup\sigma_2$. The joints divide $W$ into two faces: the ket face $J$, with $u\in[0,\beta/2]$, and the bra face $J^*$, with $u\in[\beta/2,\beta]$, which is the orientation-reversed, complex-conjugated image of $J$ under the reflection $u\to\beta-u$. The boundary conditions on $J$ prepare $|\Psi\rangle$ on $\sigma$, and the wall is recovered by gluing $J^*$ to $J$ along $\sigma$ (Fig.~\ref{fig:gluing}). On $W$ we fix the conformal class of the induced metric,
\begin{equation}
h_{ab}\,dy^a dy^b=r(u,\Omega)^2\left(du^2+d\Omega_2^2\right),\;\;\; u\sim u+\beta ,
\label{eq:wall-metric}
\end{equation}
and integrate over the conformal factor $r(u,\Omega)$ with additional boundary conditions on the joints and faces.

We first fix the geometry on each joint to be a sphere of radius equal to that of the unit-charge magnetic extremal horizon, 
\begin{equation}
r_0=\frac{\sqrt{\pi}}{e M_{\rm Pl}} \gg \frac{1}{M_{\rm Pl}}.
\label{eq:R}
\end{equation}
Where the faces meet at the joints, the wall can have a corner. The corner angles are integrated over in the GPI because their conjugate variables, the joint areas, are fixed~\cite{Carlip:1993sa,Takayanagi:2019tvn,Hayward:1993my}. Following Refs.~\cite{Bousso:2026btw,Bousso:2026txw}, we add the  Hayward term to the action~\cite{Hayward:1993my,Brill:1994mb,Lehner:2016vdi}, required for the variational problem in a manifold where the boundary has a fixed-metric corner,
\begin{equation}
I_{\rm H}=-\frac{1}{8\pi G}\sum\nolimits_i\int_{\sigma_i}d^{2}z\sqrt{\gamma}\,\Theta_i ,
\label{eq:hayward}
\end{equation}
where $\gamma_{AB}$ is the induced metric on the codimension-two joint $\sigma_i$. The exterior angle $\Theta_i$ at $\sigma_i$ is positive or negative for a convex or reflex corner, respectively. With round joints of radius $r_0$, the Hayward term of Eq.~(\ref{eq:hayward}) becomes\footnote{Strictly speaking, in the absence of spherical symmetry $\Theta_i$ in Eq.~\eqref{eq:hayward-P} should be the average corner angle on the two-sphere, but when we restrict to spherically symmetric fillings, Eq.~\eqref{eq:hayward-P} will apply as written.}
\begin{equation}
I_{\rm H}=-P\sum\nolimits_i\Theta_i ,\qquad P=\frac{4\pi r_0^2}{8\pi G}=\frac{\pi}{2e^2}\gg 1  .
\label{eq:hayward-P}
\end{equation}

We next consider boundary conditions away from the joints. The conformal boundary conditions of Refs.~\cite{Bousso:2026btw,Bousso:2026txw} fix the trace $K$ of the extrinsic curvature on $\partial M$, where in terms of the outward unit normal $n^\mu$,
\begin{equation}
K_{ab}=h_a{}^\mu h_b{}^\nu\nabla_\mu n_\nu,
\qquad K=h^{ab}K_{ab}=\nabla_\mu n^\mu .
\label{eq:K-def}
\end{equation}
We fix $K$ and define
\begin{equation}
g(u,\Omega)=r_0K .
\label{eq:density}
\end{equation}
The faces then contribute to the Euclidean action via the York boundary term~\cite{Gibbons:1976ue,York:1972sj,York:1986lje},\footnote{More general boundary conditions fix a combination of $K$ and $\det h$ together with the conformal class~\cite{Liu:2024ymn}. For flat space in a spherical cavity without joints, Ref.~\cite{Liu:2024ymn} found an unstable mode at fixed $K$ that changes the radius of the cavity uniformly. The fixed metric on the joints excludes this mode. Modes that vary along the $S^1$ and vanish at the joints remain. In the flat cavity, these modes are unstable only for $\beta$ above $\sqrt{2}\,\pi\simeq4.44$. The value that we choose below is smaller. We also searched numerically for unstable modes of the torus and the wormhole introduced below. We found none for the example torus of Fig.~\ref{fig:torus-wall} and the wormhole with the same corner angles. See Sec.~\ref{sec:discussion} for further discussion.}
\begin{equation}
I_{\rm F}=-\frac{1}{24\pi G}
\int_{\partial M} d^3y\,\sqrt{\det h}\,K .
\label{eq:face-action}
\end{equation}

We now fix our conditions for the gauge field by prescribing the pullback of $A$ on the wall, up to boundary gauge transformations. Since $A$ is fixed on the wall, no Maxwell boundary term is needed. Specifically, we take
\begin{equation}
A|_{W}=-\frac{1}{2}\cos\vartheta\,{\rm d}\varphi ,
\label{eq:holonomy}
\end{equation}
where $\vartheta$ and $\varphi$ are angular coordinates on the two-sphere of the wall. This boundary condition sets $A$ to the potential of a unit monopole, defined in two patches as usual, so it fixes unit magnetic flux through the two-sphere of $W$.

On each wall, we impose Eq.~(\ref{eq:holonomy}) only up to a constant shift of the component of $A$ along the circle. Such a shift is not a gauge transformation, since it changes the holonomy of $A$ around the circle. We denote this holonomy by $\theta$ and impose an additional boundary condition on it. Instead of fixing $\theta$, we integrate over it with the normalized measure on $\mathrm{U}(1)$. To see its effect, note that $\theta$ is conjugate to the electric charge $Q$ of Eq.~(\ref{eq:charge}). At fixed $\theta$, the sector of electric charge $Q$ therefore contributes to the GPI with a phase, and the integral of this phase over $\theta$ is
\begin{equation}
\int_0^{2\pi}\frac{d\theta}{2\pi}\,e^{i\theta Q}=\delta_{Q,0} .
\end{equation}
The additional boundary condition thus projects the prepared state onto zero electric charge. With $\theta$ held at zero instead, every electric charge would contribute with equal weight, and electrically charged black hole fillings would enter the GPI.

The boundary conditions on $W$ are invariant under the reflection $u\rightarrow \beta-u$. As a result, the GPI on $W$ computes the norm of the state $|\Psi\rangle$ prepared by $J$,
\begin{equation}
Z=\langle\Psi|\Psi\rangle \ge 0 .
\label{eq:W}
\end{equation}
We bound the moments and cumulants of this observable, which follow from Eq.~(\ref{eq:moments-gpi}). Hereafter, $\kappa_n$ denotes the $n$th cumulant of the $Z$ that we have constructed.

To fully fix our observable $Z$, we must specify the remaining boundary conditions in this class---namely, the value of $\beta$ and the function $g(u)$---which with the benefit of hindsight we carefully choose as follows: 
\begin{equation}
\begin{aligned}
		\beta&=\frac{31}{10},\\
		g(u)&= \begin{cases}(\beta-4u)/\beta, & 0\le u\le \frac{\beta}{2}, \\
        (4u-3\beta)/\beta, & \frac{\beta}{2}\le u\le \beta .
        \end{cases}
\end{aligned}
	\label{eq:data}
\end{equation} 
The function $g(u)$ is piecewise linear and continuous.

In the next two sections, we will compute the leading contributions to the mean $\kappa_1$ and variance $\kappa_2$ of $Z$ for the boundary conditions of Eq.~(\ref{eq:data}). These two cumulants suffice to test the positivity bound in Eq.~(\ref{eq:positivity}) only if the $\kappa_3$ term is negligible. As we show below, the two-boundary wormhole that gives $\kappa_2$ has vanishing action. In contrast, the leading fillings that give $\kappa_1$ and $\kappa_3$ each have action $2\pi P$, making the $\kappa_3$ term subdominant to $\kappa_2^2$. Thus, Eq.~(\ref{eq:positivity}) reduces at leading order to
\begin{equation}
\kappa_2 \le \kappa_1^2,
\qquad\text{or equivalently,}\qquad
\overline{Z^2} \le 2(\overline{Z})^{2}.\label{eq:truncatedpositivity}
\end{equation}
For our fillings, the neglected term is smaller than $\kappa_2^2$ by a factor of order $e^{-4\pi P}$.

\section{Mean}\label{sec:mean}
\begin{figure}[t]
\centering
\includegraphics[width=\columnwidth]{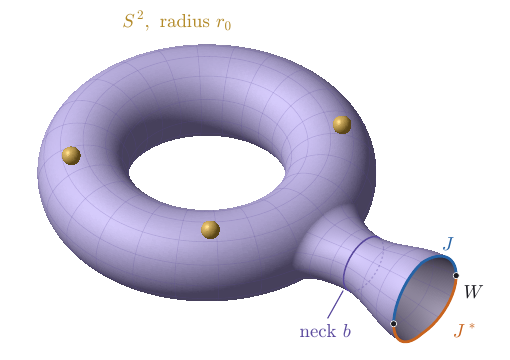}
\caption{Cartoon of the torus of Eq.~(\ref{eq:torus-metric}), the dominant filling of the wall. The figure suppresses the two-sphere and shows the remaining two directions. The gold spheres indicate the size of the $S^2$ over a point, which is $r_0$ everywhere. The drawing shows the topology of the remaining surface $\Sigma$ but not its metric, which has constant negative curvature. The rim of the tube is the wall $W$. On it, the joints $\sigma_1$ and $\sigma_2$ (black dots) separate the ket face $J$ (blue) from the bra face $J^*$ (orange). The two faces meet at the joints with corners. The tube joins the handle along the neck (purple), a closed geodesic of circumference $b$.}
\label{fig:torus}
\end{figure}

For $\kappa_1$, $M$ fills a single wall of topology $S^1\times S^2$. We first assume that the relevant saddles share the rotational symmetry of the boundary conditions. Thus, the conformal factor $r(u,\Omega)$ of Eq.~(\ref{eq:wall-metric}) depends only on $u$. By Birkhoff's theorem, every spherically symmetric solution of the Einstein--Maxwell equations is locally static. In other words, every point has a neighborhood in which the metric is static. The dependence on $u$, which plays the role of a compactified Euclidean time on the wall, therefore enters only through the shape of the wall. The simplest such fillings would close off smoothly in one of two ways. In a {\it cap}, the $S^2$ shrinks to zero size, which the unit flux of $W$ prevents. In a {\it bolt}, a Euclidean black hole in the parlance of Ref.~\cite{Gibbons:1979xm}, the $S^1$ shrinks at a horizon; see Fig.~\ref{fig:bolt} in \ref{appendix}, where we show that no such filling exists. Instead, the filling can end on a handle, see Fig.~\ref{fig:torus}.

As we will see, the leading saddle with our prescribed boundary conditions is the following {\it torus} configuration filling the wall $W$, a locally Euclidean Bertotti--Robinson space~\cite{Brill:1992ydn}, which is manifestly a solution to the Einstein--Maxwell equations,
\begin{equation}
\begin{aligned}
ds^2&=r_0^2\,ds^2_\Sigma+r_0^2d\Omega_2^2,\\
F&=\frac{1}{2}\sin\vartheta\,{\rm d}\vartheta\wedge{\rm d}\varphi ,
\end{aligned}
\label{eq:torus-metric}
\end{equation}
where $ds^2_\Sigma$ is a metric of curvature $-1$ on a surface $\Sigma$ with one handle and one boundary circle. The torus has topology $\Sigma\times S^2$ and unit magnetic flux through the sphere, as the boundary conditions on $W$ require. The torus is locally static. However, it is not stationary, since a hyperbolic metric on a surface with a handle has no Killing vector (see Sec.~3.4.2 of Ref.~\cite{Saad:2019lba}). Such a vector would have to be invariant under the two hyperbolic isometries associated with the cycles of the handle. These isometries have different axes, so no Killing vector of the hyperbolic plane is invariant under both. The stationary fillings that we consider in \ref{appendix} therefore do not include the torus. Near the wall, the metric on $\Sigma$ is
\begin{equation}
ds^2_\Sigma=dv^2+\left(\frac{b}{2\pi r_0}\right)^2\cosh^2\!v\,d\phi^2,\qquad \phi\sim\phi+2\pi ,
\label{eq:collar}
\end{equation}
where the circle at $v=0$ is the neck, beyond which $\Sigma$ continues into the handle. Such a metric exists for every neck circumference $b$. To construct it, we take a hyperbolic pair of pants with three geodesic boundaries. One boundary is the neck, and the other two have equal lengths. Gluing these two boundaries to each other gives the handle~\cite{Saad:2019lba}. Their length and the relative twist between them are free parameters.

\begin{figure}[t]
\centering
\includegraphics[width=\columnwidth]{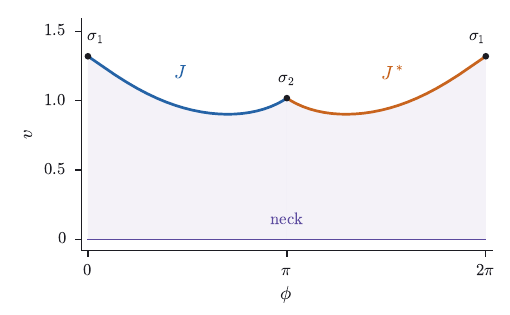}
\caption{A plot of the torus wall for the boundary conditions in Eq.~(\ref{eq:data}), drawn in the plane of $\phi$ and $v$ of Eq.~(\ref{eq:collar}). As an example, we choose corner angles of $1$ at $\sigma_1$ and $1.2$ at $\sigma_2$, for which $b\simeq 1.82\,r_0$. The ket face $J$ (blue) runs from the joint $\sigma_1$ to the joint $\sigma_2$ (black dots). The bra face $J^*$ (orange) is its mirror image and returns to $\sigma_1$ after $\phi$ advances by $2\pi$.}
\label{fig:torus-wall}
\end{figure}

In the geometry of Eq.~(\ref{eq:collar}), the wall traces a curve $v(u)$, $\phi(u)$, with a two-sphere of radius $r_0$ over each point. With tangent angle $\alpha(u)$, this curve obeys
\begin{equation}
\begin{aligned}
v'&=\sin\alpha,\qquad \phi'=\frac{2\pi r_0}{b}\,\frac{\cos\alpha}{\cosh v},\\
\alpha'&=\tanh v\,\cos\alpha-g(u),
\end{aligned}
\label{eq:torus-wall}
\end{equation}
where ${}' = d/du$. The first two equations give the induced metric of Eq.~(\ref{eq:wall-metric}), and the third ensures that the extrinsic curvature complies with the boundary condition of Eq.~\eqref{eq:density}. The torus is a solution to this system of equations that closes after $\phi$ advances by $2\pi$. This condition fixes the neck circumference in terms of the wall,
\begin{equation}
b=r_0\oint_{S^1}\frac{\cos\alpha}{\cosh v}\,du .
\label{eq:neck}
\end{equation}
The faces can meet at the joints with corners. Our boundary conditions fix the metric of each joint, but they do not fix the corner angle. This angle is conjugate to the area of the joint, so the GPI integrates over it. Equation~(\ref{eq:torus-wall}) determines each face up to isometries of the hyperbolic plane. Once the faces are joined, only the two corner angles remain free. They determine $b$ through Eq.~(\ref{eq:neck}). The walls therefore form a two-parameter family, labeled by these angles. We show below that all of these fillings have the same action, so the angles affect only the prefactor of $\kappa_1$; Fig.~\ref{fig:torus-wall} shows an example. Each cumulant in the GPI is computed at leading order by summing (or, in the case of a continuous family, integrating) $e^{-I}$ over the saddles consistent with the boundary conditions. Motivated by Refs.~\cite{Carlip:1993sa,Takayanagi:2019tvn}, which demonstrate conjugacy of the corner angles and joint areas, and results in JT gravity~\cite{Saad:2019lba,Goel:2020yxl}, we assume that the measure over the corner angles---which define our moduli space of classical solutions---is regular. Since the respective actions computing the mean and variance are uniform across each family, and provided loop corrections are subdominant,\footnote{Of course, there are regions of the moduli space---e.g., small $b$---where loop corrections from the short neck become large, and the semiclassical approximation breaks down. As in Ref.~\cite{DiUbaldo:2026lcl}, we assume that such contributions are negligible for the purposes of our GPI calculation.} the integral over the space of saddles does not affect our argument or conclusions.

The on-shell action $I_1$ of the torus determines
\begin{equation}\label{eq:kappa1lap}
\kappa_1 \simeq e^{-I_1}
\end{equation}
(throughout omitting prefactors on cumulants). We compute this action exactly using the Gauss--Bonnet theorem. We first evaluate the bulk terms of the action. The Einstein--Hilbert term vanishes, since the curvatures of the two factors $\Sigma$ and $S^2$ cancel. The Maxwell term is proportional to the area of $\Sigma$,
\begin{equation}
I_{\rm M}=\frac{1}{4e^2}\int_M d^4x\sqrt{g}\,F_{\mu\nu}F^{\mu\nu}=P\,\frac{{\rm Area}(\Sigma)}{r_0^2} ,
\label{eq:throat-maxwell}
\end{equation} 
where ${\rm Area}(\Sigma)$ is measured in the metric $r_0^2\,ds^2_\Sigma$. The face term of Eq.~(\ref{eq:face-action}) follows directly from $g(u)$, since the wall has constant radius $r_0$:
\begin{equation}\hspace{-1.6mm}
I_{\rm F}=-\frac{1}{3}\,\beta \bar g\,P ,\;\;{\rm defining}\;\; \bar g=\frac{1}{\beta}\oint_{S^1}g(u)\,du \hspace{-1.2mm}
\label{eq:s}
\end{equation}
as the average of $g(u)$ around the circle. The final contribution is the Hayward term of Eq.~(\ref{eq:hayward-P}), which sums the corner angles $\Theta_1$ and $\Theta_2$ at the joints. The Gauss--Bonnet theorem for $\Sigma$ determines this sum,
\begin{equation}
\int_{\Sigma}\mathcal{K}\,dA+\oint_{\partial\Sigma}k\,d\ell+\sum\nolimits_i\Theta_i=2\pi\chi(\Sigma) ,
\label{eq:gauss-bonnet}
\end{equation}
where $\mathcal{K}$ is the Gaussian curvature of $\Sigma$, $k$ is the geodesic curvature of its boundary, and $\chi$ is the Euler characteristic. For our surface $\Sigma$, which has one handle and one boundary circle, these quantities are
\begin{equation}
\begin{split}
\chi(\Sigma)&=-1,\\
\int_{\Sigma}\mathcal{K}\,dA&=-\frac{{\rm Area}(\Sigma)}{r_0^2},\\
\oint_{\partial\Sigma}k\,d\ell&=\beta \bar g .
\end{split}
\label{eq:gb-terms}
\end{equation}
Using Eq.~(\ref{eq:gb-terms}), we find
\begin{equation}
\sum\nolimits_i\Theta_i=\frac{{\rm Area}(\Sigma)}{r_0^2}-\beta \bar g-2\pi ,
\end{equation} 
so
\begin{equation}
	I_{\rm H}=\beta \bar g\,P+2\pi P-P\,\frac{{\rm Area}(\Sigma)}{r_0^2} .
	\label{eq:throat-hayward}
\end{equation} 
Combining Eqs.~(\ref{eq:throat-maxwell}), (\ref{eq:s}), and (\ref{eq:throat-hayward}), we obtain
\begin{equation}
I_1=\frac{2\beta \bar g}{3}\,P+2\pi P .
\label{eq:torus-action}
\end{equation} 
The area has canceled, so the action depends on $\Sigma$ only through its Euler characteristic. 
For the boundary conditions of Eq.~(\ref{eq:data}), $\bar g$ vanishes, and
\begin{equation}
I_{1} = 2\pi P  .
\end{equation} 

In Eq.~(\ref{eq:kappa1lap}), we have omitted the contributions from other fillings of $W$. Each additional handle raises the action by $4\pi P$. Without a handle, $\Sigma$ could be a disk or a noncompact surface. Our boundary conditions exclude the disk. The simplest noncompact surface is the cusp of Eq.~(\ref{eq:cusp}), which has vanishing action for our boundary conditions. The cusp would therefore dominate over the torus and remove the exponentially large violation of positivity that we find in Sec.~\ref{sec:magmono}. However, it is excluded because we assume that the GPI sums only over compact $M$. We discuss the disk and the cusp in \ref{appendix}.

Thus, fillings with handles are the only compact, spherically symmetric fillings of $W$ with constant sphere radius. By Birkhoff's theorem, which does not assume stationarity, any other compact, spherically symmetric filling is locally a Reissner--Nordstr\"om solution. 
Relying partly on a numerical search, in \ref{appendix} we find no such solution, aside from the locally Bertotti--Robinson construction discussed above.
There, we also consider stationary, axisymmetric fillings, including charged spinning bolts (i.e., black hole fillings). These results provide strong evidence that the torus dominates among the real fillings that we can analyze. However, our analysis does not cover every filling without spherical symmetry. In particular, it does not cover those that are not stationary. In Eq.~(\ref{eq:kappa1lap}), we therefore assume that no other filling dominates over the torus. A filling that we missed could remove the violation of positivity only if its action were zero or negative.

\begin{figure}[t]
\centering
\includegraphics[width=\columnwidth]{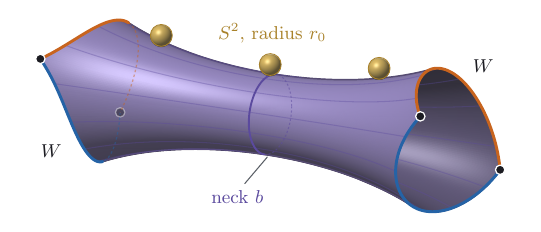}
\caption{Cartoon of the wormhole in Eq.~(\ref{eq:wormhole}), with conventions as in Fig.~\ref{fig:torus}. This Euclidean Bertotti--Robinson throat has constant sphere radius $r_0$ and unit magnetic flux through the sphere. The throat connects two walls of unit flux, as labeled.}
\label{fig:throat}
\end{figure}

\section{Variance}\label{sec:variance}

The second cumulant corresponds to a wall built from two disjoint copies of $S^1\times S^2$, for which the leading\footnote{More conservatively, we need not assert that the wormhole is the leading contribution to $\kappa_2$, since any other positive addition of the form $e^{-I_2}$ would only increase the variance and thereby sharpen the contradiction we derive with Eq.~(\ref{eq:positivity}). In order to cancel the wormhole, a negative contribution from an unstable saddle would have to dominate the sum defining $\kappa_2$, leading to a pathological negative variance in the absence of fine-tuned cancellation.} contribution is given by a {\it wormhole} (Fig.~\ref{fig:throat}), the following unit-charge throat configuration of topology $[0,1]\times S^1 \times S^2$:
\begin{equation}
\begin{aligned}
ds^2&=r_0^2dv^2+\left(\frac{b}{2\pi}\right)^2\cosh^2v\,d\phi^2+r_0^2d\Omega_2^2,\\
F&=\frac{1}{2}\sin\vartheta\,{\rm d}\vartheta\wedge{\rm d}\varphi,\\
|v|&\le v(u),\qquad \phi\sim\phi+2\pi ,
\end{aligned}
\label{eq:wormhole}
\end{equation}
where $v$ is the dimensionless radial coordinate of the throat, whose $\mathrm{AdS}_2$ radius is $r_0$. 
This is again locally Euclidean Bertotti--Robinson space, a quotient of the solution in Eq.~\eqref{eq:disk}~\cite{Brill:1992ydn}, so it is manifestly a solution of the Einstein--Maxwell equations.
The two walls follow symmetric trajectories $v=\pm v(u)$, and the neck has circumference $b$. The field strength $F$ has unit magnetic flux through the sphere, as the boundary conditions on $W$ require. 
Consistent with our conventions throughout, we assume that the abelian gauge group is ${\rm U}(1)$ and not ${\rm O}(2)$, so that smooth, orientable $\mathbb{Z}_2$ quotients of the wormhole are absent.

We have numerically verified that wormhole fillings consistent with our boundary conditions exist. As for the torus, our boundary conditions do not fix the corner angles, so the wormholes form a continuous family. The two walls in Eq.~(\ref{eq:wormhole}) have the same pair of angles, which determines $b$ through Eq.~(\ref{eq:neck}). We show below that all members have the same action. We now evaluate the action of the wormhole by the same steps as for the torus. 
Let $\Sigma$ denote its hyperbolic factor, the surface spanned by $v$ and $\phi$ in Eq.~(\ref{eq:wormhole}). This surface is an annulus bounded by the two walls. The Einstein--Hilbert term again vanishes, and the Maxwell term is again given by Eq.~(\ref{eq:throat-maxwell}). Since there are now two walls, the face term is twice that of Eq.~(\ref{eq:s}). The Hayward term sums the corner angles $\Theta_i$ at the four joints of the two walls. In the Gauss--Bonnet theorem of Eq.~(\ref{eq:gauss-bonnet}), the boundary integral also doubles, while the Euler characteristic of the annulus vanishes. Thus,
\begin{equation}
\sum_{i=1}^{4}\Theta_i=\frac{{\rm Area}(\Sigma)}{r_0^2}-2\beta \bar g .
\end{equation} 
Combining the Maxwell, face, and Hayward terms, we obtain the semiclassical prediction
\begin{equation}
\kappa_2\simeq e^{-I_2},\qquad I_2=\frac{4\beta \bar g}{3}\,P ,
\label{eq:kappa2}
\end{equation}
where $I_2$ is the full wormhole action. For the boundary conditions of Eq.~(\ref{eq:data}), $\bar g$ vanishes, and\footnote{Defining the Euclidean partition function through a Lorentzian path integral shows that horizonless stationary saddles, such as periodic empty AdS, contribute to the GPI~\cite{Marolf:2022ybi}. Unfortunately, these analyses assume stationary boundary conditions, but we anticipate that a generalization of their argument applies to our wormhole. See further comments in Sec.~\ref{sec:discussion}. 
}
\begin{equation}
I_{2}=0.
\end{equation}

The throat has only a single unit of magnetic flux. Even so, weak electric coupling makes the magnetic coupling large. The sphere radius $r_0$ of Eq.~(\ref{eq:R}) is inversely proportional to $e$ in Planck units and is therefore macroscopic. In this weak-coupling limit, we hold $\beta$ and $g(u)$ fixed as in Eq.~\eqref{eq:data}. The neck circumference $b$ then grows in proportion to $r_0$, as does every other length scale of the throat. All curvatures are therefore small in Planck units, and we have semiclassical control over the throat without taking a large-charge limit. 

\section{Magnetic Monopoles to the Rescue}\label{sec:magmono}

With the $\kappa_3$ term neglected, Eq.~(\ref{eq:positivity}) requires that the variance not exceed the square of the mean. The actions of the torus in Eq.~(\ref{eq:torus-action}) and of the wormhole in Eq.~(\ref{eq:kappa2}) instead give
\begin{equation}
\frac{\kappa_2}{\kappa_1^2}\simeq e^{2I_1-I_2},\qquad 2I_1-I_2=4\pi P>0 .
\label{eq:Delta}
\end{equation}
Without additional matter, four-dimensional Einstein--Maxwell theory at weak coupling therefore {\it violates} ensemble positivity.

Suppose that additional matter leaves Einstein--Maxwell theory valid at the cavity scale $r_0=\sqrt{\pi}/eM_{\rm Pl}$ defined in Eq.~\eqref{eq:R}, so that the torus and the wormhole remain saddles. Such matter can change the cumulants only through new fillings of the walls. A state of integer magnetic charge $\tilde q_{\rm sol}$ can fill a wall only with matching flux, so the wall $W$ requires unit charge. We nonetheless keep $\tilde q_{\rm sol}$ general for the moment, because the argument below restricts it independently.  
For simplicity taking such a state to be a static, spherically symmetric, horizonless soliton, i.e., a magnetic monopole~\cite{Lee:1991vy}, its metric is
\begin{equation}
\begin{aligned}
ds^2&=\lambda(r)^2 f(r)\,d\tau^2+\frac{dr^2}{f(r)}+r^2d\Omega_2^2,\\
f(r)&=1-\frac{2Gm(r)}{r},
\end{aligned}
\label{eq:soliton-metric}
\end{equation}
where $m(r)$ is the Misner--Sharp mass enclosed within areal radius $r$~\cite{Misner:1964je,Hayward:1994bu} and $\lambda(r)$ is a positive function. 
Without loss of generality, a static and spherically symmetric source must have a stress tensor of the form 
\begin{equation}
T^\mu_{\;\;\nu} = {\rm diag}(-\rho(r),p_r(r),p_\perp(r),p_\perp(r))
\end{equation}
for energy density $\rho$ and radial and tangential pressures $p_r$ and $p_\perp$.
The Einstein equations relate the functions in Eq.~\eqref{eq:soliton-metric} to these sources via
\begin{equation}
\begin{aligned}
\frac{dm}{dr}&=4\pi r^2\rho,\qquad
\frac{d\log\lambda}{dr}=\frac{4\pi G\,r\,(\rho+p_r)}{f},\\
m_{\rm T}(r)&=\frac{r^2}{2G\lambda}\frac{d(\lambda^2 f)}{dr}\\
&=\int_0^r\!4\pi\bar r^2\lambda\,(\rho+p_r+2p_\perp)\,d\bar r .
\end{aligned}
\label{eq:field-equations}
\end{equation}
The second line gives the relation for the Tolman mass $m_{\rm T}(r)$~\cite{Tolman:1930zz} (equivalently, the Komar mass contained within a sphere of radius $r$). Outside a core of radius $r_{\rm c}$, the only source is the magnetic field. The exterior solution is then 
\begin{equation}
\begin{aligned}
F&=\frac{\tilde q_{\rm sol}}{2}\sin\vartheta\,{\rm d}\vartheta\wedge{\rm d}\varphi,\qquad \lambda=1,\\
m(r)&=m_{\rm sol}-\frac{\tilde q_{\rm sol}^2r_0^2}{2Gr},\quad
m_{\rm T}(r)=m_{\rm sol}-\frac{\tilde q_{\rm sol}^2r_0^2}{Gr}.
\end{aligned}
\label{eq:masses}
\end{equation} 
This exterior has the metric of Eq.~(\ref{eq:rn-metric}), with the soliton mass $m_{\rm sol}$ and the charge $\tilde q_{\rm sol}$. 

Centered in the cavity, this soliton gives a compact filling with topology $S^1\times B^3$ if its core fits inside the wall. Since the wall has radius $r_0$ at the joints, this condition requires $r_{\rm c}<r_0$. We assume the
null energy condition in the core. Since the soliton cannot have a horizon inside the cavity, $f(r)>0$ for $r\leq r_0$, and so the null energy condition and
Eq.~(\ref{eq:field-equations}) imply 
\begin{equation}
\begin{split}
&\frac{d}{dr}\left(m_{\rm T}+2\lambda m\right)\\
&=4\pi
r^2\lambda\left[\frac{\rho+p_r}{f}+2\left(\rho+p_\perp\right)\right]\geq 0 .
\label{eq:nec}
\end{split}
\end{equation}
Both $m$ and $m_{\rm T}$ vanish at a regular center, so $m_{\rm T}+2\lambda m$ is nonnegative at $r_{\rm c}$. 
With Eq.~(\ref{eq:masses}),  the conditions together yield
\begin{equation}
\frac{2\tilde q_{\rm sol}^2}{3}\leq\frac{Gm_{\rm sol}\,r_{\rm c}}{r_0^2}<\frac{Gm_{\rm sol}}{r_0}<\frac{1+\tilde q_{\rm sol}^2}{2} .
\label{eq:core-bound}
\end{equation}
The first inequality sharpens the estimate of Ref.~\cite{Arkani-Hamed:2006emk} for $m_{\rm sol} r_{\rm c}$. Comparing the
two ends of this chain leaves only unit charge. 
The soliton mass lies in the window
\begin{equation}
\frac{2r_0}{3G}<m_{\rm sol}<\frac{r_0}{G}=\frac{\sqrt{\pi}}{e}M_{\rm Pl}.
\label{eq:mass-bound}
\end{equation}
The soliton is therefore lighter than the unit-charge extremal magnetic black hole, i.e., the monopole is superextremal.

\begin{figure}[t]
\centering
\includegraphics[width=\columnwidth]{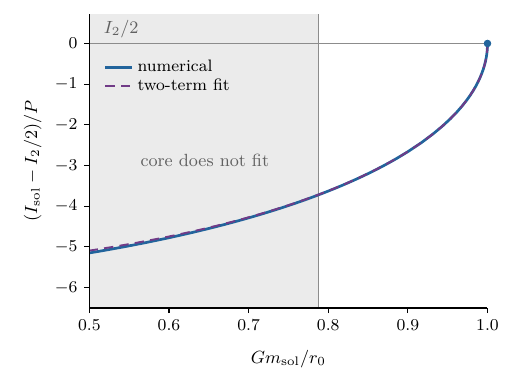}
\caption{Action $I_{\rm sol}$ of the soliton filling, measured from half the wormhole action $I_2$ and divided by $P$, as a function of the soliton mass $m_{\rm sol}$ for the boundary conditions of Eq.~(\ref{eq:data}). The difference is negative for every mass below the extremal mass and vanishes there as a square root.}
\label{fig:soliton}
\end{figure}

The wall $W$ of this filling lies outside the core, where the metric is the Reissner--Nordstr\"om solution in Eq.~(\ref{eq:rn-metric}). It therefore obeys the same equations as the wall of a charged bolt.\footnote{Unlike a charged bolt, which cannot fill the unit-flux wall (see \ref{appendix}), the monopole is best thought of as a charged {\it cap}, smoothly filling the wall without a horizon.} For the boundary conditions of Eq.~(\ref{eq:data}), the wall dips below $r_0$ between the joints. The first inequality of Eq.~(\ref{eq:core-bound}) then lets the core fit inside the wall only for soliton masses above $0.787$ of the extremal mass in Eq.~(\ref{eq:mass-bound}). We find such a wall numerically for a sequence of several hundred masses between this value and the extremal mass, and it varies smoothly along the sequence.  Since the soliton is static, the Hamiltonian constraint reduces the bulk action of the filling, including that of the core, to a term on the wall~\cite{Iyer:1995kg,Hawking:1995ap,Brown:1994um},
\begin{equation}
I_{\rm sol}=\frac{1}{2}\oint_{S^1}m_{\rm T}(r)\,\tau'\,du+I_{\rm F}+I_{\rm H} .
\label{eq:soliton-action}
\end{equation}
As before, $r(u)$ and $\tau(u)$ describe the wall, and $I_{\rm F}$ and $I_{\rm H}$ are the face and Hayward terms of Eqs.~(\ref{eq:face-action}) and (\ref{eq:hayward-P}). Thus, $I_{\rm sol}$ depends on the soliton only through $m_{\rm sol}$. To compare it with the wormhole action, we evaluate its mass derivative and its extremal limit, 
\begin{equation}
\frac{dI_{\rm sol}}{dm_{\rm sol}}=\beta_{\rm sol}>0,\qquad
\lim_{m_{\rm sol}\to r_0/G}I_{\rm sol}=\frac{I_2}{2} ,
\label{eq:first-law}
\end{equation}
where $\beta_{\rm sol}$ is the period of $\tau$. Since the filling has no horizon, the wall alone fixes this period. The first relation holds at fixed boundary conditions because $m_{\rm sol}$ is conjugate to $\beta_{\rm sol}$~\cite{Gibbons:1976ue}. We also checked this relation numerically. In the extremal limit, the exterior near the wall becomes a throat of the form of Eq.~(\ref{eq:wormhole}). Since $\bar g = 0$ for our boundary conditions, the face action vanishes for the extremal throat, and so applying the Gauss--Bonnet theorem forces the bulk and corner terms to cancel, meaning that $I_{\rm sol}$ approaches zero, giving the second relation in Eq.~\eqref{eq:first-law}. For every soliton that fits in the cavity in our GPI, these two relations place $I_{\rm sol} < I_2/2$ (Fig.~\ref{fig:soliton}).

Since $I_1 > I_2/2$ by Eq.~(\ref{eq:Delta}), comparing the torus action $I_1$ and wormhole action $I_2$, the soliton filling dominates the mean, i.e., $\kappa_1$ is now $\simeq e^{-I_{\rm sol}}$, not $e^{-I_1}$. The exponent in Eq.~(\ref{eq:Delta}) is then replaced by 
\begin{equation}
2I_{\rm sol}-I_2\simeq -17.4\, P\,x^{1/2}  + 6.0\,P\,x^{3/2},
\label{eq:soliton-sqrt}
\end{equation}
where $x = 1-(Gm_{\rm sol}/r_0)$. The  fit in Eq.~(\ref{eq:soliton-sqrt}) reproduces the numerical action to within one percent for all masses above $0.787$ times the extremal mass. For soliton masses between $0.787$ and $0.967$ of the extremal mass, this negative exponent removes the violation of Eq.~(\ref{eq:positivity}).\footnote{We note that the monopole saddle is actually unstable for $Gm_{\rm sol}/r_0>0.9674$. 
At this mass, the corner at $\sigma_1$ becomes reflex, and every reflex corner is unstable to localized perturbations of sufficiently high angular momentum.
See Ref.~\cite{Liu:2023jvm} for how negative modes are identified and how Wick rotation is handled when the conformal and transverse-traceless modes couple. Reference~\cite{Liu:2024ymn} applies this method to walls with fixed conformal class and $K$. In our setup, the two types of modes couple at the wall because the variation of $K$ contains both. They also couple in the bulk because of the background flux.} Under the assumptions of this section, ensemble positivity therefore requires a unit-charge, superextremal, horizonless magnetic soliton that fits inside the cavity.

At this point, one may wonder whether by the strict inequality in Eq.~\eqref{eq:mass-bound} we have ruled out supersymmetric models that contain an exactly extremal monopole but no superextremal ones, as happens for electrically charged BPS states in, e.g., Refs.~\cite{Harlow:2022ich,FierroCota:2023bsp}.\footnote{This does not apply to ${\cal N}=1$ supersymmetry, due to the absence of four-dimensional BPS particles~\cite{Ooguri:2016pdq}.} 
However, in a supersymmetric theory with ${\cal N} \geq 2$, one generically has additional massless scalars in the spectrum, dramatically changing the low-energy EFT and invalidating the Reissner--Nordstr\"om bolts that we had to check in \ref{appendix} in constructing our positivity violation. 
Even assuming that a qualitatively similar analysis could be obtained, and if we could construct boundary conditions in the GPI that would give rise to a would-be positivity violation, an exactly extremal monopole would make the comparison marginal. In particular, its exponent in Eq.~(\ref{eq:soliton-sqrt}) vanishes by Eq.~(\ref{eq:first-law}), so positivity would be decided by subleading effects that we do not analyze.
In any case, our analysis assumes that no exactly extremal magnetic soliton exists, and under this assumption we indeed derive the necessity of superextremal monopoles.

\section{Discussion}\label{sec:discussion}
We have argued that ensemble positivity leaves two possibilities. In the first, Einstein--Maxwell theory fails at the cavity scale $r_0$, so new physics appears below the scale $eM_{\rm Pl}$. In the second, the theory contains a unit-charge magnetic monopole of size $<r_0$. Such a soliton is superextremal, since its mass obeys Eq.~(\ref{eq:mass-bound}). One may object that the wall $W$ has unit flux by construction, so that this unit charge is put in by hand. 
However, $Z$ is an admissible nonnegative observable, so the bound for $W$ must hold whatever the spectrum is. Only a new filling of $W$ can restore this bound.
A theory with only solitons of larger charge would therefore still violate it. 
Moreover, Eq.~(\ref{eq:core-bound}) restricts the charge independently of the wall, since no soliton of larger charge fits inside a cavity of radius $r_0$. We view our argument as an explicit derivation of the magnetic version of the sharpened WGC proposed in Ref.~\cite{Ooguri:2016pdq}. Importantly, we emphasize that our derivation does not apply to supersymmetric theories in which additional massless scalars invalidate our low-energy EFT, but we expect a similar derivation to be applicable.

\begin{figure}[t]
\centering
\includegraphics[width=0.95\columnwidth]{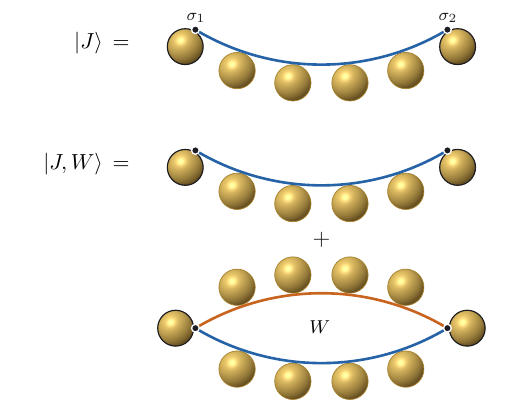}
\caption{A schematic picture of the boundary conditions associated with the $|J,W\rangle$ and $|J\rangle$ vectors used to derive Eq. (\ref{eq:positivity}).}
\label{fig:baddata}
\end{figure}

As mentioned in the introduction, we emphasize that our argument does not need to rely on ensemble positivity if one is allowed to prepare states with disconnected closed components~\cite{DiUbaldo:2026tkx}. For example, consider a state defined by the boundary conditions illustrated in Fig.~\ref{fig:baddata}. 
We have the ket half of the wall $J$ as before, but also a full additional copy of a disconnected wall $W$. For $c\in \mathbb{R}$ we define the state 
\begin{equation}
|v\rangle = |J,W\rangle-c\,|J\rangle .
\end{equation} 
Requiring its norm to be nonnegative gives
\begin{equation}
\langle v|v\rangle=\overline{Z^3}-2c\,\overline{Z^2}+c^2\,\overline{Z}\ge 0 .
\end{equation}
Setting $c=\overline{Z^2}/\overline{Z}$ then yields the third inequality of Eq.~(\ref{eq:x-positivity}) and hence Eq.~(\ref{eq:positivity}).
Thus, even a skeptic of the ensemble interpretation of the GPI can still safely conclude that the magnetic WGC follows from positivity of state norms, although the relevant state takes a rather unusual form.

\begin{figure}[t]
\centering
\includegraphics[width=\columnwidth]{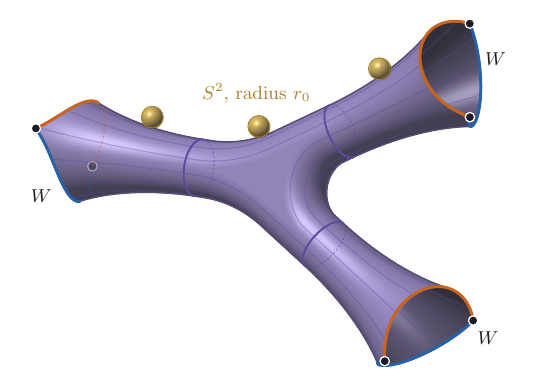}
\caption{Cartoon of the three-wall saddle with conventions as in Fig.~\ref{fig:torus}.  The filling is locally Euclidean Bertotti--Robinson space with unit flux and connects three walls of unit flux, as labeled. Like the wormhole of Fig.~\ref{fig:throat}, this pair of pants has constant sphere radius $r_0$ and unit magnetic flux through the sphere, and each of its legs has a neck (purple).}
\label{fig:pants}
\end{figure}

Our derivation is not an axiomatic proof, relying as it does on a semiclassical GPI rather than a microscopic description of quantum gravity.
However, there is room to strengthen the specific assumptions used in this paper.
First, we tested the stability of the torus and the wormhole only numerically, and an analytic proof would be desirable. Each belongs to a continuous family of saddles with the same action. Some members of these families have unstable modes (e.g., members with a reflex corner), however, we assume throughout that unstable saddles do not contribute appreciably to the cumulants for our observable computed by the GPI.
For the torus of Fig.~\ref{fig:torus-wall} and the wormhole with the same corner angles, we found no unstable mode for them. Since the unstable members have the same action as the stable ones, they cannot overcome the exponential suppression of $\kappa_1$. For $\kappa_2$, we assume that the contribution of the unstable members does not cancel that of the stable ones. To avoid the violation, this cancellation would have to be exact up to a relative correction that is exponentially small in $P$. The restoration by a monopole also requires that $\kappa_2$ be nonnegative and no larger than $\kappa_1^2$. The monopole fills a single wall, and it raises $\kappa_1$ enough for the wormhole contribution to satisfy this bound. However, we have not searched for other two-wall fillings in a theory with monopoles. We therefore assume that they do not spoil the bound.
However, the fact that the pure Einstein--Maxwell theory {\it without} monopoles exhibited the positivity violation we identified did {\it not} require this assumption.

Second, for the boundary conditions of Eq.~(\ref{eq:data}), we have provided evidence, but have not rigorously proven, that the torus dominates the mean in the semiclassical limit. Our analysis in \ref{appendix} relies partly on a numerical search, and it covers only some classes of real, compact, orientable fillings. We assume that neither other real fillings nor off-shell contributions compete with the torus. We also assume that the integration contour excludes complex saddles. This assumption is essential, since we find a complex saddle that would otherwise dominate the mean, even in the presence of a monopole (see \ref{appendix}). Third, we have assumed that $\kappa_3$ is sufficiently suppressed.\footnote{A three-wall filling of a pair of pants of constant radius $r_0$ has the same Euler characteristic as the torus and hence the same action $2\pi P$. This action is sufficiently suppressed that positivity is violated without a monopole contribution; see Fig.~\ref{fig:pants}. However, it is technically possible there is some other three-wall filling we missed that is not sufficiently suppressed.} Nonetheless, even if the boundary conditions in Eq.~(\ref{eq:data}) turn out to violate one of these assumptions, we expect that suitable alternatives exist that satisfy them all.

Another issue deserving of further investigation, independent of the microscopic description, is the formal definition of the integration contour, which determines which saddles contribute. The Euclidean GPI cannot simply be an integral over real metrics, because the Euclidean action is unbounded from below on them. This is the conformal mode problem~\cite{Gibbons:1978ac,Marolf:2022ntb,Horowitz:2025zpx}, and addressing it is beyond the scope of this work. However, we do note that one of the most well-developed approaches to the conformal mode problem is not immediately applicable in our setting. This approach takes the Lorentzian path integral as fundamental and defines the Euclidean path integral via an integral over the Lorentzian time period~\cite{Marolf:2022ybi,Kolanowski:2026gii}. This procedure currently relies on stationary boundary conditions, whereas ours depend on $u$. In addition, the Lorentzian versions of our boundary conditions are ill-posed~\cite{Liu:2025xij}.\footnote{See Ref.~\cite{Anninos:2026bmd} for work in this direction. It would be interesting if one could engineer ensemble positivity violation for a variation of the boundary condition considered in Ref.~\cite{Anninos:2026bmd}.} Nonetheless, we hope that a suitable generalization will provide a concrete definition of the GPI contour in our setting.

We emphasize that the electric WGC~\cite{Arkani-Hamed:2006emk} imposes a separate condition on the spectrum than what we derived. It requires a state of mass $m$ and nonzero integer electric charge $q$ satisfying
\begin{equation}
m < \frac{e\,|q|}{\sqrt{4\pi}}\,M_{\rm Pl} .
\label{eq:electric-wgc}
\end{equation}
The existence of a horizonless monopole alone gives no bound on the mass-to-charge ratio of an electrically charged particle. A connection arises if the Compton wavelength of a charged field sets the monopole core radius $r_{\rm c}$, as in the case of the $W$ bosons in Refs.~\cite{Lee:1991vy,Breitenlohner:1991aa}.
With $|\tilde q_{\rm sol}|=1$, one can rearrange the inequalities in Eq.~\eqref{eq:core-bound} to conclude that $r_{\rm c}>2r_0/3$, which then gives $m\sim r_{\rm c}^{-1}\lesssim r_0^{-1}$. For unit charge, this reproduces the scale in Eq.~(\ref{eq:electric-wgc}), but leaves undetermined the order-one coefficient that decides whether the particle satisfies the inequality.

Other notable previous works connecting the GPI to the WGC include Refs.~\cite{DiUbaldo:2026rly,Maldacena:2026jqd}, which constrain charged particles via circle-reduced axionic wormholes~\cite{DiUbaldo:2026rly} or their Bertotti--Robinson uplifts~\cite{Maldacena:2026jqd}, both of which are destabilized by wrapped superextremal particles. 
In order to regulate the mean, Ref.~\cite{DiUbaldo:2026rly} had to assume a convergent one-boundary partition function. Working in a finite cavity, we instead obtain both the mean and the variance from real saddles. This calculation assumes that off-shell and complex contributions neither dominate the mean nor cancel the wormhole in the variance.

Finally, previous justifications of the WGC~\cite{Kats:2006xp,Cheung:2014ega,Cheung:2018cwt,Cheung:2019cwi,Goon:2019faz,Hamada:2018dde,Arkani-Hamed:2021ajd,Heidenreich:2016aqi,Heidenreich:2024dmr,Harlow:2015lma,Harlow:2018tng,Montero:2016tif,Montero:2018fns,Cordova:2022rer,Ooguri:2016pdq,Crisford:2017gsb,Fisher:2017dbc,Hod:2017uqc,Shiu:2016weq,Heidenreich:2017sim} have proven weaker forms of the conjecture or tested its viability in particular contexts.
The WGC has been checked within perturbative string theory~\cite{Heidenreich:2016aqi,Heidenreich:2024dmr}, motivated in holographic contexts~\cite{Harlow:2015lma,Harlow:2018tng,Montero:2016tif,Montero:2018fns}, and connected to higher-form symmetries~\cite{Cordova:2022rer}, decay of ${\rm AdS}$~\cite{Ooguri:2016pdq}, and cosmic censorship~\cite{Crisford:2017gsb}.
Other approaches have bounded the parameters in particular ansatz theories via thermodynamics~\cite{Fisher:2017dbc,Hod:2017uqc} or tested the WGC via cutoff arguments~\cite{Shiu:2016weq,Heidenreich:2017sim}. One powerful approach to proving the WGC asks whether positivity bounds~\cite{Adams:2006sv} on higher-derivative corrections in the Einstein--Maxwell effective theory force black holes themselves to satisfy the conjecture~\cite{Kats:2006xp,Cheung:2014ega,Cheung:2018cwt,Cheung:2019cwi,Goon:2019faz,Hamada:2018dde,Arkani-Hamed:2021ajd}.
However, this program does not establish the existence of charged {\it particles}, i.e., superextremal states with order-one charge.
We have derived the magnetic form of this stronger, phenomenologically relevant version of the WGC in this work.


\bigskip

\noindent \emph{Note added:} In the course of finishing this paper, we became aware of Ref.~\cite{DiUbaldo:2026lcl}, which also uses positivity of the GPI to argue for the WGC, albeit with constrained instantons in asymptotically flat space, whereas our finite-wall prescription yields a real wormhole saddle with a numerically computable action.

\bigskip

\noindent {\bf Acknowledgments:} We thank Raphael Bousso, Cliff Cheung, Gabriele Di Ubaldo, Carolina Figueiredo, Daniel Harlow, Ben Heidenreich, Luca Iliesiu, Maciek Kolanowski, Henry Lin, Juan Maldacena, Dawid Maskalaniec, Vinicius Nevoa, Sanjay Raman, Jorge Santos, Gautam Satishchandran, Cumrun Vafa, Aron Wall, and Ying Zhao for helpful discussions.  We especially thank Daniel Harlow for sharing unpublished notes. We also thank Hofie Hannesdottir for discussions on running the calculations through Gemini. The work of A.H. was supported by the U.S. Department of Energy, Office of Science, Office of High Energy Physics of the U.S. Department of Energy under grant number  DE-SC0012567 (High Energy Theory research) and by DOE grant contract number DE-SC0025937. In addition, A.H.'s contribution was supported by complimentary access to Google Antigravity and frontier Gemini 4 Argon and Gemini 4 Carbon provided through Google's program to accelerate scientific workflows in Google Antigravity.
The work of G.N.R. was supported at Harvard by the U.S. Department of Energy (DE-SC/0007870), by the Simons Foundation (602883), by the Simons Collaboration on Celestial Holography, and by the Simons Investigator in Physics Award (MP-SIP-0001737). 

\bigskip

\noindent {\bf AI statement:} 
The analysis described in this paper made substantive use of AI models.
The authors proposed combining finite-wall boundary conditions with ensemble positivity. Gemini 4 Argon suggested using magnetic solitons to restore positivity, and Gemini 4 Carbon and Neon later helped refine the argument. GPT-6 Astra (OpenAI) and Claude Opus 5.5 (Anthropic) were used for formatting, editing, and cross-checks. 
The authors checked all derivations
and references, and take full responsibility for the content of this paper.

\appendix 
\setcounter{equation}{0}
\renewcommand{\theequation}{A\arabic{equation}}

\section*{\texorpdfstring
  {Appendix:\\Other Fillings for the Mean}
  {Appendix: Other Fillings for the Mean}}

  \makeatletter
\def\@currentlabel{the Appendix}
\label{appendix}
\makeatother
Other fillings of the wall $W$ could a priori compete with the torus. In the main text, we assumed that the fillings are spherically symmetric. We first complete the analysis of this case. We then replace spherical symmetry by stationarity, keeping axial symmetry. We leave aside solutions with neither spherical symmetry nor stationarity, since we do not have sufficient computational control over the space of such solutions.

By Birkhoff's theorem, a spherically symmetric filling is locally either Bertotti--Robinson space or a Reissner--Nordstr\"om solution. The radius of the two-sphere is constant in the first case and varies in the second. Apart from Bertotti--Robinson fillings with handles, we find no real, compact, orientable filling of $W$ in either case. The only other real, orientable filling that we find with an action below that of the torus is a noncompact Bertotti--Robinson geometry. This geometry also arises in the extremal limit of the Reissner--Nordstr\"om solution. For stationary fillings, we first show that an axisymmetric wall in these two geometries must be spherical. We then exclude real charged spinning bolts in the Kerr--Newman family. Finally, we consider stationary fillings outside this family. A finite wall can in principle bound a region of a solution with pathological behavior at infinity, such as a black hole distorted by an external quadrupole field. However, we argue that our boundary conditions generically exclude such fillings. These arguments concern only real saddles, so the last subsection states our assumptions about off-shell and complex contributions.

\subsection{Fillings of constant sphere radius}
We begin with fillings in which the two-sphere has the constant radius $r_0$. They have the form of Eq.~(\ref{eq:torus-metric}), where $\Sigma$ is now any hyperbolic surface bounded by the wall. The main text considered surfaces with handles. The simplest surface without a handle is the hyperbolic disk $H^2$, which gives global Euclidean Bertotti--Robinson space~\cite{Iliesiu:2022onk}, 
\begin{equation}
\begin{aligned}
ds^2&=r_0^2\left(dv^2+\sinh^2\!v\,d\phi^2\right)+r_0^2d\Omega_2^2,\\
F&=\frac{1}{2}\sin\vartheta\,{\rm d}\vartheta\wedge{\rm d}\varphi,\\
0&\le v\le v(u),\qquad \phi\sim\phi+2\pi .
\end{aligned}
\label{eq:disk}
\end{equation} 
In this candidate, the $S^1$ of the wall shrinks at the center of the disk, as in a bolt. Each face of its wall is a curve of prescribed curvature joining the two joints. By the Gauss--Bonnet theorem of Eq.~(\ref{eq:gauss-bonnet}), the area of the disk enclosed by this wall would be
\begin{equation}
\frac{{\rm Area}(H^2)}{r_0^2}=\oint_{S^1}g(u)\,du+\Theta_1+\Theta_2-2\pi ,
\label{eq:disk-area}
\end{equation}
where $\Theta_1$ and $\Theta_2$ are the corner angles of the wall. The integral of $g(u)$ vanishes for the boundary conditions of Eq.~(\ref{eq:data}), and each corner angle $\Theta_i$ is smaller than $\pi$.\footnote{Each $\Theta_i$ is an exterior angle, equal to $\pi$ minus the positive interior angle. At a reflex corner, the interior angle exceeds $\pi$, so $\Theta_i$ is negative.} The right-hand side is therefore negative, so this filling does not exist.

The second candidate without a handle is a hyperbolic solution that we dub the {\it cusp},
\be 
\begin{aligned}\label{eq:cusp}
ds^2&=r_0^2\left(\frac{d\rho^2}{\rho^2}+\rho^2 d\phi^2\right)+r_0^2d\Omega_2^2,\\
F&=\frac{1}{2}\sin\vartheta\,{\rm d}\vartheta\wedge{\rm d}\varphi,\\
0 &\leq \rho \le \rho(u),\qquad \phi\sim\phi+2\pi .
\end{aligned}
\ee
This geometry is locally Euclidean ${\rm AdS}_2 \times S^2$, a patch of Bertotti--Robinson space~\cite{Brill:1992ydn} in Poincar\'e coordinates, which is a standard solution of the Einstein--Maxwell equations. It also describes the region infinitely far down the throat of the extremal Reissner--Nordstr\"om black hole of unit charge, whose horizon has radius $r_0$.
This cusp filling is smooth but noncompact, since its circle shrinks to zero size only at infinite distance. Following the simplest rules of the GPI, which sums over compact $M$~\cite{Stanford:2025llj}, we assume that the cusp does not contribute.\footnote{This exclusion is crucial, since for every wall the cusp has half the wormhole action $I_2$ of Eq.~(\ref{eq:kappa2}). Even if we tried to include the cusp, as in Ref.~\cite{Hawking:1994ii} or as a limit of compact geometries, the one-loop Casimir energy would remove it. In a thermal state, the one-loop stress tensor diverges at an extremal horizon~\cite{Anderson:1995fw}, so the corrected solution ends in a singularity, where its action generically diverges.}

\begin{figure}[t]
\centering
\includegraphics[width=0.65\columnwidth]{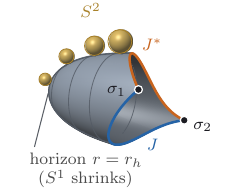}
\caption{Cartoon of a bolt, such as the Euclidean black hole in Eq.~(\ref{eq:rn-metric}), with conventions as in Fig.~\ref{fig:torus}. The $S^1$ shrinks at the horizon, of radius $r_h$. The $S^2$ keeps a finite size there.}
\label{fig:bolt}
\end{figure}

\subsection{Reissner--Nordstr\"om fillings}
We next consider fillings in which the radius of the two-sphere varies. They are regions of the Euclidean magnetic Reissner--Nordstr\"om black hole of integer charge $\widetilde Q$ (Fig.~\ref{fig:bolt}),
\begin{equation}
\begin{aligned}
ds^2&=f(r)\,d\tau^2+\frac{dr^2}{f(r)}+r^2d\Omega_2^2,\\
f(r)&=1-\frac{2GM_{\rm BH}}{r}+\frac{\widetilde Q^2r_0^2}{r^2}.
\end{aligned}
\label{eq:rn-metric}
\end{equation}
This solution has magnetic flux $\widetilde Q$ through its two-sphere. However, Eq.~(\ref{eq:holonomy}) fixes unit flux through the two-sphere of $W$, so black holes with any other charge cannot fill the wall. The only candidates therefore have unit charge.

Nonzero magnetic flux prevents the $S^2$ from shrinking, so the simplest candidate filling is a region of Eq.~(\ref{eq:rn-metric}) with topology $D^2 \times S^2$. The wall traces a curve $(\tau(u), r(u))$ bounding the disk $D^2$ in a Euclidean ($f(r) > 0$) region that contains the joint radius $r_0$ and avoids the $r = 0$ singularity. At unit charge, requiring $f(r_0) > 0$ imposes
\begin{equation}
G M_{\mathrm{BH}} < r_0 .\label{eq:range}
\end{equation} 
At the upper end of this range, the black hole becomes extremal, and the wall sits infinitely far down its throat. The filling is then the cusp of Eq.~(\ref{eq:cusp}). 

Within the mass range of Eq.~(\ref{eq:range}), the wall's $S^1$ can shrink on $D^2$ in one of two ways. The first option is that, in a bolt, $\tau$ is periodic and the wall winds around the Euclidean time circle, which must then shrink at a horizon inside $D^2$. However, a solution in this mass range is superextremal and has no horizon. Thus, no unit-charge bolt exists. 

A second option is that, because the wall is not invariant under translations of $\tau$, $(\tau(u), r(u))$ can instead have zero net winding in $\tau$ ($\oint d\tau = 0$), forming a contractible loop in the $(\tau, r)$ plane that bounds a horizonless disk $D^2$. Such fillings without a horizon are candidates across the entire range of parameters in Eq.~\eqref{eq:range}. 

The wall of such a filling has a two-sphere of radius $r(u)$ over each point of the loop. With tangent angle $\alpha(u)$, this curve obeys
\begin{equation}
\begin{aligned}
\tau'&=\frac{r\cos\alpha}{\sqrt{f}},\qquad r'=r\sqrt{f}\,\sin\alpha,\\
\alpha'&=\left[\sqrt{f}+\frac{d(r\sqrt{f})}{dr}\right]\cos\alpha-\frac{r}{r_0}\,g(u) .
\end{aligned}
\label{eq:rn-wall}
\end{equation}

We have not rigorously excluded such fillings analytically.  Instead, we numerically solved for their walls, measuring $M_{\rm BH}$ in units of the unit-charge extremal mass.
The search covered masses from $-1000$ to just below the extremal mass, which is $1$ in these units. 
We found that {\it none} of the tested cases gives a closed wall with zero net winding in $\tau$ that bounds a compact filling. (The filling must lie on the side of $W$ for which $n^\mu$ in Eq.~\eqref{eq:K-def} is the outward normal.) Hence, these solutions could not contribute to the GPI. We take these numerical results as strong evidence for discarding these solutions.

The same results exclude horizonless regions of Eq.~(\ref{eq:rn-metric}) with handles or with several walls. On such a region, the windings in $\tau$ along the walls must add up to zero, and the walls must enclose a positive area in the $(\tau,r)$ plane. At each tested mass, we find either no solution for a ket face that starts and ends at $r_0$ or exactly two. Since $g(u)$ is odd about the midpoint of each face, a solution traversed backward is again a solution. The two solutions that we find are related in this way. They contribute opposite, nonzero amounts to the winding and opposite amounts to the enclosed area. Each bra face is the mirror image of a ket face and contributes the same amounts as that ket face. Walls with zero total winding therefore contain faces of opposite winding equally often, so they enclose zero net area.

\subsection{Stationary, axisymmetric fillings}
We now replace the spherical symmetry of the filling by stationarity and axial symmetry. Our boundary conditions do not require a spherical wall, since the GPI integrates over the conformal factor $r(u,\Omega)$ in Eq.~(\ref{eq:wall-metric}). Above, the wall was ${\rm SO}(3)$ symmetric, with a conformal factor depending only on $u$, because we assumed that the whole filling has this symmetry. However, we now show that, in the geometries above, Eqs.~(\ref{eq:wall-metric}) and~(\ref{eq:holonomy}) force an axisymmetric wall to be spherical. We write the angular part of Eq.~(\ref{eq:wall-metric}) in terms of coordinates $(\hat\vartheta,\hat\varphi)$, which are also the angles in Eq.~(\ref{eq:holonomy}). They are distinct from the bulk angles $(\vartheta,\varphi)$ in Eq.~(\ref{eq:rn-metric}). We also relabel $r$ in Eq.~(\ref{eq:wall-metric}) as $\hat r$ to distinguish it from the $r$ in Eq.~(\ref{eq:rn-metric}), so that
\begin{equation}
d\Omega_2^2=d\hat\vartheta^2+\sin^2\!\hat\vartheta\,d\hat\varphi^2,\qquad r(u,\Omega)=\hat r(u,\hat\vartheta) .
\label{eq:axi-wall-metric}
\end{equation}
The wall is embedded in Eq.~(\ref{eq:rn-metric}) via
\begin{equation}
\begin{aligned}
\tau&=\tau(u,\hat\vartheta), & r&=r(u,\hat\vartheta),\\
\vartheta&=\vartheta(u,\hat\vartheta), & \varphi&=\hat\varphi+\Phi(u,\hat\vartheta),
\end{aligned}
\label{eq:axi-embed}
\end{equation}
taking $\partial_{\hat\varphi}\varphi=+1$ without loss of generality. Since Eq.~(\ref{eq:rn-metric}) is diagonal, vanishing of the $du\,d\hat\varphi$ and $d\hat\vartheta\,d\hat\varphi$ cross-terms in Eq.~(\ref{eq:wall-metric}) forces $\Phi$ to be constant, so we set $\Phi=0$ by a rigid rotation. Matching $h_{\hat\varphi\hat\varphi}$ then fixes $\hat r$ algebraically,
\begin{equation}
\hat r(u,\hat\vartheta)=r(u,\hat\vartheta)\frac{\sin\vartheta(u,\hat\vartheta)}{\sin\hat\vartheta} .
\label{eq:rhat-bolt}
\end{equation}
Equation~(\ref{eq:holonomy}) requires $\cos\vartheta-\cos\hat\vartheta$ to be constant on the wall. This difference vanishes at the poles, so $\vartheta=\hat\vartheta$ everywhere. Equation~(\ref{eq:rhat-bolt}) then implies that $\hat r$ equals $r$, and matching $h_{\hat\vartheta\hat\vartheta}$ requires
\begin{equation}
f\left(\partial_{\hat\vartheta}\tau\right)^2+\frac{1}{f}\left(\partial_{\hat\vartheta}r\right)^2=0 .
\label{eq:spherical-wall}
\end{equation}
Both terms are nonnegative in the Euclidean region, so $\tau$ and $r$ depend only on $u$. The wall is therefore spherical and obeys Eq.~(\ref{eq:rn-wall}). The same argument applies to the Bertotti--Robinson fillings above and in the main text.

We now add rotation to the charged bolt, which gives a candidate filling that is stationary but not spherically symmetric. The rotating bolt of charge $\widetilde Q$ is the Euclidean Kerr--Newman solution. For a real rotation parameter $a$, its metric and potential $A$ for its field strength $F$ are~\cite{Gibbons:1976ue}
\be 
\begin{aligned}\label{eq:kn}
ds^2&=\frac{\Delta}{\Xi}\left(d\tau+a\sin^2\!\vartheta\,d\varphi\right)^2+\Xi\left(\frac{dr^2}{\Delta}+d\vartheta^2\right)  \\
&\quad+\frac{\sin^2\!\vartheta}{\Xi}\left[(r^2-a^2)\,d\varphi-a\,d\tau\right]^2, \\
A&=-\frac{\widetilde Q\cos\vartheta}{2\,\Xi}\left[(r^2-a^2)\,d\varphi-a\,d\tau\right], \\
\Delta&=r^2-2GM_{\rm BH}\,r-a^2+\widetilde Q^2r_0^2,  \\
\Xi&=r^2-a^2\cos^2\!\vartheta . 
\end{aligned}
\ee
The fixed potential of Eq.~(\ref{eq:holonomy}) excludes real rotating bolts at unit charge, the only charge that can fill our wall. To see this, we embed an axisymmetric wall into Eq.~(\ref{eq:kn}) via Eq.~(\ref{eq:axi-embed}). Because the cross-terms $h_{u\hat\varphi}$ and $h_{\hat\vartheta\hat\varphi}$ vanish in Eq.~(\ref{eq:wall-metric}), this embedding obeys
\begin{equation}
\begin{aligned}
g_{\tau\varphi}\,\partial_u\tau+g_{\varphi\varphi}\,\partial_u\varphi&=0,\\
g_{\tau\varphi}\,\partial_{\hat\vartheta}\tau+g_{\varphi\varphi}\,\partial_{\hat\vartheta}\varphi&=0 .
\end{aligned}
\end{equation} 
Using these two relations to eliminate the derivatives of $\varphi$, we obtain the pullback components $A_u$ and $A_{\hat\vartheta}$ of $A$ in Eq.~(\ref{eq:kn}) in terms of a function $\omega$,
\begin{equation}
\begin{aligned}
A_u&=\omega\,\partial_u\tau,\qquad A_{\hat\vartheta}=\omega\,\partial_{\hat\vartheta}\tau,\\
\omega&=\frac{\widetilde Q\,a\,\Delta\cos\vartheta}{2\left[(r^2-a^2)^2+\Delta\,a^2\sin^2\!\vartheta\right]} .
\end{aligned}
\label{eq:kn-pullback}
\end{equation} 
On $W$, the boundary conditions of Eq.~(\ref{eq:holonomy}) have vanishing $F_{u\hat\vartheta}$, which by Eq.~(\ref{eq:kn-pullback}) requires
\begin{equation}
{\rm d}\omega\wedge{\rm d}\tau=0\quad\text{on } W .
\end{equation}
Thus, $\omega$ is constant along every level set of $\tau$ on the wall. 

\begin{figure}[t]
\centering
\includegraphics[width=\columnwidth]{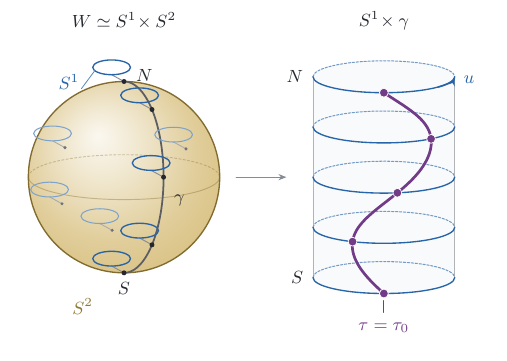}
\caption{Illustration of the argument in text that the winding of $\tau$ once around each $S^1$ implies that a level set of $\tau$ contains a path running from pole to pole on the two-sphere.}
\label{fig:tau}
\end{figure}

For a bolt, $\tau$ winds once around the wall, so at each point on the $S^2$, there is at least one point on the $S^1$ where $\tau$ takes on a given value in $[0,\beta_{\rm BH})$, where $\beta_{\rm BH}$ is the period of $\tau$.
Joining up these choices of points on the $S^1$ on a path running from pole to pole on the $S^2$, we find by continuity that a level set of fixed $\tau$ contains a curve that connects the two poles; see Fig.~\ref{fig:tau} for an illustration.
By Eq.~(\ref{eq:kn-pullback}), $\omega$ vanishes where this curve crosses the equatorial plane of the bulk. At the poles, however, $\omega$ is nonzero because $\Delta$ is positive in the Euclidean region and both $a$ and $\widetilde Q$ are nonzero. This contradiction shows that no real rotating unit-charge bolt fills $W$. This argument does not cover rotating fillings with zero net winding in $\tau$, which we assume do not compete with the torus.

Finally, a finite wall in principle allows stationary fillings that are not regions of the Kerr--Newman solutions. In particular, static vacuum solutions can have multipole fields that grow at large distance~\cite{Weyl:1917gp,Geroch:1982bv}. Asymptotically flat boundary conditions exclude such solutions. A filling of a finite wall, however, contains only a bounded region in which the fields remain finite, so this obstruction does not apply. 

One example is the Schwarzschild solution distorted by an external quadrupole field~\cite{Geroch:1982bv,Shoom:2017metamorphoses}. This solution is neutral, so the unit flux of $W$ already excludes it. However, the counting below also applies at unit charge. In Weyl coordinates $\tau$, $\rho$, $z$, and $\varphi$, the metric of a static, axisymmetric solution is~\cite{Weyl:1917gp}
\begin{equation}
ds^2 = e^{2U} d\tau^2 + e^{-2U}\!\left[e^{2\gamma}(d\rho^2 + dz^2) + \rho^2 d\varphi^2\right],
\label{eq:Weyldef}
\end{equation}
where $U$ and $\gamma$ are functions of $\rho$ and $z$. 
Parameterizing an axisymmetric wall by $(u,\hat\vartheta,\hat\varphi)$ with conformal factor $\hat r(u,\hat\vartheta)$ as in Eq.~(\ref{eq:axi-wall-metric}), we embed $W$ into Eq.~(\ref{eq:Weyldef}) via
\begin{equation}
\begin{aligned}
\tau&=\tau(u,\hat\vartheta), &\qquad \rho&=\rho(u,\hat\vartheta),\\
z&=z(u,\hat\vartheta), &\qquad \varphi&=\hat\varphi+\Phi(u,\hat\vartheta) . 
\end{aligned}
\label{eq:weyl-embed}
\end{equation}
Like Eq.~(\ref{eq:rn-metric}), the metric in Eq.~(\ref{eq:Weyldef}) is diagonal. The absence of the $du\,d\hat\varphi$ and $d\hat\vartheta\,d\hat\varphi$ cross-terms in Eq.~(\ref{eq:wall-metric}) therefore again forces $\Phi$ to be constant, so we set $\Phi=0$ by a rigid rotation. Matching $h_{\hat\varphi\hat\varphi}$ algebraically fixes $\hat r$ analogously with Eq.~\eqref{eq:rhat-bolt},
\begin{equation}
\hat r(u,\hat\vartheta)=e^{-U(\rho,z)}\rho(u,\hat\vartheta) \csc\hat\vartheta .
\label{eq:rhat-weyl}
\end{equation}
The three remaining functions $\tau$, $\rho$, and $z$ of $(u,\hat\vartheta)$ must satisfy four partial differential equations from Eqs.~(\ref{eq:wall-metric}) and (\ref{eq:density}), which are specified by
\begin{equation}
\begin{aligned}
h_{u\hat\vartheta}&=0,\qquad h_{uu}=\hat r^2,\qquad h_{\hat\vartheta\hat\vartheta}=\hat r^2,\\
g(u)&=r_0 K ,
\end{aligned}
\label{eq:overdetermined}
\end{equation}
with $\hat r=r_0$ at the joints. Equation~(\ref{eq:holonomy}) imposes a further condition, since it fixes the potential on the wall. The system is therefore overdetermined and hence generically has no solutions.
Spherical walls in the geometry of Eq.~(\ref{eq:rn-metric}) are an exception. For them, the conditions on $h_{u\hat\vartheta}$, $h_{\hat\vartheta\hat\vartheta}$, and the potential hold identically. Thus, only two ordinary differential equations remain for $\tau(u)$ and $r(u)$.
Although this counting covers only static metrics, the overdetermination motivates restricting our attention to the Kerr--Newman family and its limits among stationary, axisymmetric fillings.

\subsection{Off-shell and complex contributions}
The arguments above concern only real saddles, so we need two further assumptions. First, we assume that off-shell contributions to the mean are subdominant. Such contributions exist, since $W$ also bounds the product of a disk $D^2$ and a two-sphere. Metrics of this topology appear in the GPI, although we find no real saddle among them. 

Second, we ignore complex saddles. This assumption is needed because a bolt filling of $W$ exists at complex $M_{\rm BH}$. Since our boundary conditions are real, these saddles come in complex-conjugate pairs. We find numerically a pair with masses and actions
\begin{equation}
\begin{split}
GM_{\rm BH}&\simeq\left(0.890\pm0.247\,i\right)r_0,\\
I&\simeq\left(-4.77\pm4.61\,i\right)P .
\end{split}
\label{eq:complex-pair}
\end{equation}
If included, this pair would dominate over the torus and over every monopole that fits in the cavity. At leading order, its contribution to $\kappa_1$ oscillates as $P$ varies, with an amplitude of order $e^{4.77P}$. Thus, $\kappa_1$ would be negative for some values of $P$, even in the presence of a monopole. This would contradict the first inequality of Eq.~(\ref{eq:x-positivity}). We therefore assume that the integration contour, discussed in Sec.~\ref{sec:discussion}, excludes such saddles.

\vfill

\bibliographystyle{goodbib}
\bibliography{refs}

\setcounter{secnumdepth}{3}
\setcounter{section}{0}
\setcounter{subsection}{0}
\setcounter{equation}{0}
\setcounter{figure}{0}
\renewcommand{\thesection}{S\arabic{section}}
\renewcommand{\thesubsection}{\thesection.\arabic{subsection}}
\makeatletter
\renewcommand{\p@subsection}{}
\makeatother
\renewcommand{\theequation}{S\arabic{equation}}
\renewcommand{\thefigure}{S\arabic{figure}}
\renewcommand{\theHsection}{SM.\arabic{section}}
\renewcommand{\theHsubsection}{\theHsection.\arabic{subsection}}
\renewcommand{\theHequation}{SM.\arabic{equation}}
\renewcommand{\theHfigure}{SM.\arabic{figure}}

\end{document}